\documentclass[10pt,twocolumn]{article}
\usepackage[T1]{fontenc}
\usepackage[english]{babel}
\usepackage[margin=0.68in,top=0.70in,bottom=0.72in]{geometry}
\usepackage{booktabs}
\usepackage{array}
\usepackage{amsmath,amssymb}
\usepackage{graphicx}
\usepackage{xcolor}
\usepackage{caption}
\usepackage{microtype}
\usepackage{stfloats}
\usepackage{placeins}
\usepackage{enumitem}
\usepackage{balance}
\usepackage{xspace}
\usepackage{url}

\graphicspath{{../figures/}{figures/}{./}}
\definecolor{citecolor}{HTML}{0071BC}
\definecolor{linkcolor}{HTML}{ED1C24}
\usepackage[pagebackref=false,breaklinks=true,colorlinks,citecolor=citecolor,linkcolor=linkcolor,urlcolor=citecolor,bookmarks=false]{hyperref}

\newcommand{\bench}{DriftSID-Bench\xspace}
\newcommand{\tablestyle}[2]{\setlength{\tabcolsep}{#1}\renewcommand{\arraystretch}{#2}\centering\footnotesize}
\renewcommand{\paragraph}[1]{\vspace{1.2mm}\noindent\textbf{#1}}
\makeatletter
\renewcommand{\section}{\@startsection{section}{1}{\z@}{-2.6ex \@plus -0.6ex \@minus -0.2ex}{1.3ex \@plus 0.2ex}{\normalfont\large\bfseries\raggedright}}
\makeatother

\begin{document}

\twocolumn[
\begin{@twocolumnfalse}
\begin{center}
  {\LARGE\bfseries DriftSID-Bench\par}
  \vspace{0.30em}
  {\large\normalfont Measuring Semantic-ID Codebook Drift, Head-vs-Cold Trade-Offs,\\[0.10em]
  and Serving Physics in Generative Recommendation\par}
  \vspace{0.68em}
  {\normalsize\bfseries Rishabh Misra\par}
  \vspace{0.18em}
  {\small Afterdays LLC \enspace $\cdot$ \enspace \texttt{rishabhmisra33@gmail.com} \enspace $\cdot$ \enspace \href{https://rishabhmisra.github.io/datasets/driftsid-bench/}{\texttt{rishabhmisra.github.io/datasets/driftsid-bench}}\par}
\end{center}
\vspace{0.50em}
\begin{list}{}{\setlength{\leftmargin}{0.46in}\setlength{\rightmargin}{0.46in}\setlength{\topsep}{0pt}\setlength{\partopsep}{0pt}\setlength{\parsep}{0pt}}
\item\relax
{\centering\normalsize\bfseries Abstract\par}
\vspace{0.30em}
\small\noindent
Generative recommender systems replace flat million-item embedding tables with compact $L$-token Semantic IDs (SIDs) obtained by residual quantization over pretrained content embeddings. Existing offline benchmarks share a methodological leak: the Semantic-ID tokenizer is fit across the entire multi-year catalog prior to leave-last-one-out splitting, exposing future item distributions and masking longitudinal codebook drift. We introduce \bench, an open-source, strictly causal 12-window benchmark spanning 396,166 chronological interactions across 22,993 users and 12,259 items in three permissively licensed domains (\texttt{fashion}, \texttt{media}, and \texttt{knowledge}), where 57.3\% of items arrive after the $T_4$ tokenizer freeze and generate 83,304 Day-0 cold-start evaluation events. Benchmarking four tokenizers and six sequential recommendation architectures across three random seeds yields four findings. First, scale-aware orthogonal projection (\texttt{SRQ-VAE}) cuts inter-level residual coupling $|\cos(e_l, r_{l+1})|$ by $1.9\times$ to $6.7\times$ relative to Euclidean \texttt{RQ-VAE} and achieves the lowest frozen collision rate in every domain. Second, continuous dense retrieval (\texttt{Dense-SASRec}) exceeds discrete Semantic-ID models on zero-shot Day-0 cold recall by $1.9\times$ to $6.7\times$ because leaf collisions bury cold arrivals behind warm incumbents, whereas prefix-decoded SIDs improve head-repeat memorization over dense retrieval by up to $2.1\times$ while using 22\% to 49\% fewer parameters than dense and atomic-ID baselines. Third, single-pass Multi-Token Prediction calibrated with listwise ranking loss (\texttt{MTP-Rank}) lowers single-query GPU P99 decode latency by $1.2\times$ to $2.3\times$ over pure-content 3-step prefix-trie beam search while leading pure-content discrete SID models on Day-0 recall. Fourth, refitting a codebook at $T_8$ mutates over 99\% of historical tuples and degrades a frozen ranker by 12\% to 92\%, whereas retraining ranker weights over a frozen \texttt{SRQ-VAE} codebook recovers up to 97\% of a full joint re-index.
\end{list}
\vspace{1.10em}
\end{@twocolumnfalse}
]

\section{Introduction}
Industrial recommendation systems operate under constant catalog churn as seasonal apparel drops, streaming releases, and new research topics enter production. Generative retrieval models~\cite{tay2022dsi,rajput2023tiger} map each item's launch-day content vector $x_i \in \mathbb{R}^d$ into an $L$-level discrete tuple $\text{SID}(i) = (c_{i,1}, \dots, c_{i,L}) \in \{0, \dots, K-1\}^L$ via Residual Quantized Variational Autoencoders (RQ-VAE)~\cite{oord2017vqvae,lee2022rqvae}. At serving time, a causal Transformer decodes target Semantic IDs autoregressively over an active catalog prefix trie.

Despite rapid adoption across industrial ranking and retrieval stacks~\cite{singh2024better,oh2026netflix,yang2026recogem,xiao2027siger}, public offline benchmarks fit the RQ-VAE codebook across 100\% of the multi-year catalog prior to holding out each user's final interaction~\cite{ji2023leakage}. That shortcut hides a core production constraint. Once a tokenizer is frozen at window $T_4$, it cannot rewrite historical token tuples during windows $T_5$ to $T_{12}$ without invalidating the downstream sequential model's token embeddings and forcing a full catalog re-index.

\bench isolates this longitudinal deployment lifecycle through three experimental controls:
\begin{enumerate}[leftmargin=1.35em,itemsep=2pt,topsep=3pt]
  \item \textbf{Zero future-item and target-review leakage.} Tokenizers, centering statistics, collaborative Singular Value Decomposition (SVD) subspaces, and sequential models fit exclusively on windows $T_1$ to $T_4$ under timestamp-atomic boundaries ($\max(t \in T_k) < \min(t \in T_{k+1})$). Launch-day item descriptions exclude future reviews and target-user biometrics~\cite{misra2021sculpting}.
  \item \textbf{Lifecycle-stratified causal evaluation.} Every test query $(u, i^*, t)$ in $T_5$ to $T_{12}$ conditions strictly on past history ($\tau < t$) over the cumulative eligible catalog $\mathcal{C}_{\le w}$, stratified into \texttt{head\_repeat} (top-10\% pre-cutoff items), \texttt{torso}, \texttt{recent\_warm} ($5 \le \text{first\_seen} < w$), and zero-shot \texttt{day0\_cold} ($\text{first\_seen} = w$).
  \item \textbf{Contention, vocabulary mutation, and serving physics.} Codebook radices $K \in \{16, 24\}$ ($L=3$) match industrial catalog load factors ($N / K^3 \approx 0.39$), enabling direct measurement of leaf-collision tie-breaking, mid-stream $T_8$ vocabulary mutation, and single-query GPU decode latency.
\end{enumerate}

\begin{table}[!t]
\tablestyle{3.2pt}{1.10}
\begin{tabular}{llrrrrr}
\toprule
domain & span & users & items & churn & events & Day-0 \\
\midrule
\texttt{fashion} & 2011-18 & 5,591 & 5,498 & 65.1\% & 50,314 & 7,508 \\
\texttt{media} & 1998-18 & 14,022 & 1,570 & 36.2\% & 254,424 & 67,426 \\
\texttt{knowledge} & 2019-26 & 3,380 & 5,191 & 55.4\% & 91,428 & 8,370 \\
\midrule
total & 1998-26 & 22,993 & 12,259 & 57.3\% & 396,166 & 83,304 \\
\bottomrule
\end{tabular}
\caption{Longitudinal corpus summary across 12 timestamp-atomic windows ($T_1$ to $T_{12}$). Churn denotes catalog share arriving after the $T_4$ freeze ($T_5$ to $T_{12}$); Day-0 counts evaluation events in an item's arrival window.}
\label{tab:corpus}
\end{table}

\begin{figure*}[!t]
  \centering
  \includegraphics[width=0.98\textwidth]{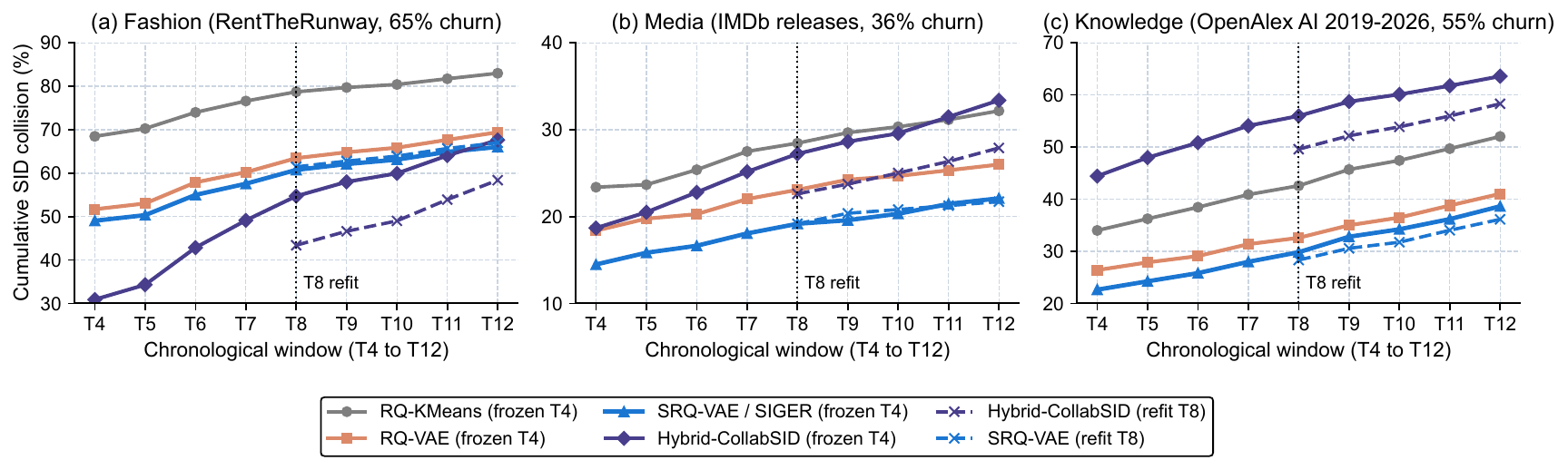}
  \caption{Cumulative Semantic-ID collision rate $\rho(T_k)$ from the $T_4$ freeze to $T_{12}$ (solid) versus a periodic $T_8$ codebook refit (dashed). Scale-aware orthogonal quantization (\texttt{SRQ-VAE}) sustains the lowest frozen collision trajectory across all three domains and tracks close to a $T_8$ refit, whereas static collaborative Level-3 codes (\texttt{Hybrid-CollabSID}) drift sharply without periodic refitting.}
  \label{fig:drift}
\end{figure*}

\begin{table*}[!b]
\tablestyle{6.8pt}{1.10}
\begin{tabular}{llrrrrrr}
\toprule
domain & tokenizer & $T_4$ coll. & $T_{12}$ frozen & drift ($\Delta$ pp) & $T_{12}$ refit $T_8$ & $|\cos(e_l, r_{l+1})|$ & OOD MSE \\
\midrule
\texttt{fashion} ($K=24$) & RQ-KMeans & 68.47\% & 82.99\% & \textbf{+14.52} & 83.25\% & 0.1332 & \textbf{1.02$\times$} \\
 & RQ-VAE ($\lambda=1$) & 51.69\% & 69.41\% & +17.72 & 70.63\% & 0.1809 & 1.10$\times$ \\
 & SRQ-VAE (SIGER) & 49.04\% & \textbf{66.02\%} & +16.98 & 66.99\% & \textbf{0.0940} & 1.14$\times$ \\
 & Hybrid-CollabSID & \textbf{30.90\%} & 67.64\% & +36.74 & \textbf{58.38\%} & N/A & N/A \\
\midrule
\texttt{media} ($K=16$) & RQ-KMeans & 23.38\% & 32.17\% & +8.79 & 27.52\% & 0.0721 & \textbf{1.19$\times$} \\
 & RQ-VAE ($\lambda=1$) & 18.38\% & 25.99\% & \textbf{+7.61} & 24.01\% & 0.0834 & 1.29$\times$ \\
 & SRQ-VAE (SIGER) & \textbf{14.49\%} & \textbf{22.10\%} & \textbf{+7.61} & \textbf{21.72\%} & \textbf{0.0125} & 1.32$\times$ \\
 & Hybrid-CollabSID & 18.68\% & 33.38\% & +14.70 & 27.90\% & N/A & N/A \\
\midrule
\texttt{knowledge} ($K=24$) & RQ-KMeans & 34.01\% & 52.03\% & +18.02 & 51.84\% & 0.0888 & \textbf{1.23$\times$} \\
 & RQ-VAE ($\lambda=1$) & 26.40\% & 41.03\% & \textbf{+14.63} & 38.55\% & 0.0847 & 1.34$\times$ \\
 & SRQ-VAE (SIGER) & \textbf{22.64\%} & \textbf{38.64\%} & +16.00 & \textbf{36.14\%} & \textbf{0.0127} & 1.39$\times$ \\
 & Hybrid-CollabSID & 44.43\% & 63.59\% & +19.16 & 58.31\% & N/A & N/A \\
\bottomrule
\end{tabular}
\caption{Tokenizer codebook collision drift ($T_4 \to T_{12}$), periodic $T_8$ refit collision rate, inter-level residual coupling $|\cos(e_l, r_{l+1})|$, and out-of-distribution (OOD) to pre-cutoff reconstruction mean squared error (MSE) ratio under identical causal centering. Best result per domain in each column is bolded (\texttt{Hybrid-CollabSID} marks 3-level semantic coupling and MSE as N/A because Level 3 quantizes collaborative SVD coordinates).}
\label{tab:tokenizers}
\end{table*}

\section{Longitudinal Benchmark Corpora}
Table~\ref{tab:corpus} summarizes the three permissively licensed (\texttt{CC BY 4.0} and \texttt{CC0-1.0}) domains in \bench. Each corpus is partitioned into 12 equal-interaction chronological windows with strict timestamp separation, and all splits ship with Croissant 1.0 metadata~\cite{akhtar2024croissant}.

In \texttt{fashion} (RentTheRunway~\cite{misra2018recsys}, \texttt{CC BY 4.0}), pre-cutoff inventory ($T_1$ to $T_4$) centers on formal evening rentals (dresses, gowns, and sheaths), whereas later windows ($T_9$ to $T_{12}$) expand into everyday subscription workwear (tops and sweaters), driving 65.1\% post-cutoff catalog churn. To eliminate target leakage, each garment's launch-day text combines intrinsic catalog category and size range strictly with fit notes from held-out non-benchmark users recorded at or before the garment's first appearance.

For \texttt{media} (IMDb releases~\cite{wan2019spoiler,misra2022imdb}, \texttt{CC BY 4.0}) and \texttt{knowledge} (OpenAlex AI works~\cite{priem2022openalex}, \texttt{CC0-1.0}), distribution shift stems from multi-decade release waves and research topic evolution. Across \texttt{media}, two decades of cinema shift toward franchise action and science-fiction releases while generating 67,426 Day-0 opening-window interactions. Across \texttt{knowledge}, citation sequences enforce strict publication causality ($t_{\text{cited}} < t_{\text{citing}}$) as focus moves from Graph Neural Networks (GNNs) and domain adaptation in 2019-2021 ($T_1$ to $T_4$) to Large Language Model (LLM) reasoning, robotics reinforcement learning, and AI safety in 2024-2026 ($T_9$ to $T_{12}$).

\section{Codebook Geometry and Collision Drift}
Dense sentence encoders such as the 384-dimensional \texttt{BAAI/\allowbreak bge-small-en-v1.5} model~\cite{xiao2024bge} concentrate item vectors inside a narrow positive cone. Fitting Euclidean residual quantizers directly on uncentered embeddings causes severe Level-1 codebook collapse (1 of 24 active centroids in preliminary ablations). To isolate quantization geometry from centering artifacts, we apply causal pre-cutoff standardization $\tilde{x}_i = (x_i - \mu_{\le 4}) / \sigma_{\le 4}$ using only $T_1$ to $T_4$ catalog statistics across every tokenizer.

We evaluate four $L=3$ tokenizers matched at $K=24$ for \texttt{fashion} and \texttt{knowledge} and $K=16$ for \texttt{media}: (1) non-parametric \texttt{RQ-KMeans}; (2) Euclidean \texttt{RQ-VAE} ($\lambda=1$, residual $v_{l+1} = v_l - e^{(l)}_{c_l}$)~\cite{rajput2023tiger}; (3) Scale-Aware Residual Quantized Variational Autoencoder (\texttt{SRQ-VAE}, from SIGER~\cite{xiao2027siger}), which projects along unit codewords via $v_{l+1} = v_l - \hat{\lambda}_l \hat{e}^{(l)}_{c_l}$ with $\lambda_l^* = \max(0, \langle v_l, \hat{e}^{(l)}_{c_l} \rangle)$ quantized into $B=16$ causal quantile bins under quantization-aware fine-tuning; and (4) \texttt{Hybrid-CollabSID}, which pairs two \texttt{SRQ-VAE} semantic prefix levels with a Level-3 cluster fit on $T_1$ to $T_4$ truncated-SVD interaction factors and imputed via Ridge regression ($\tilde{x} \mapsto u_{\text{collab}}$) for unseen arrivals.

Figure~\ref{fig:drift}, Table~\ref{tab:tokenizers}, and Figure~\ref{fig:diag}(a) reveal two structural drift patterns. First, \texttt{SRQ-VAE} cuts inter-level residual coupling $|\cos(e_l, r_{l+1})|$ by $1.9\times$ on \texttt{fashion} ($0.1809 \to 0.0940$) and $6.7\times$ on \texttt{media} and \texttt{knowledge} ($0.0834 \to 0.0125$ and $0.0847 \to 0.0127$), yielding the lowest frozen $T_{12}$ collision rate in every domain (66.02\%, 22.10\%, and 38.64\%) and staying within $0.4$ to $2.5$ percentage points of a $T_8$ refit. Second, although \texttt{Hybrid-\allowbreak CollabSID} achieves the lowest in-distribution $T_4$ collision rate on \texttt{fashion} (30.90\%) by separating visually similar garments through rental co-occurrence, its frozen collision rate surges by $+36.74$ percentage points by $T_{12}$ because Ridge-imputed collaborative vectors for out-of-distribution (OOD) categories shrink toward the pre-cutoff SVD origin.

\begin{figure*}[!t]
  \centering
  \includegraphics[width=0.98\textwidth]{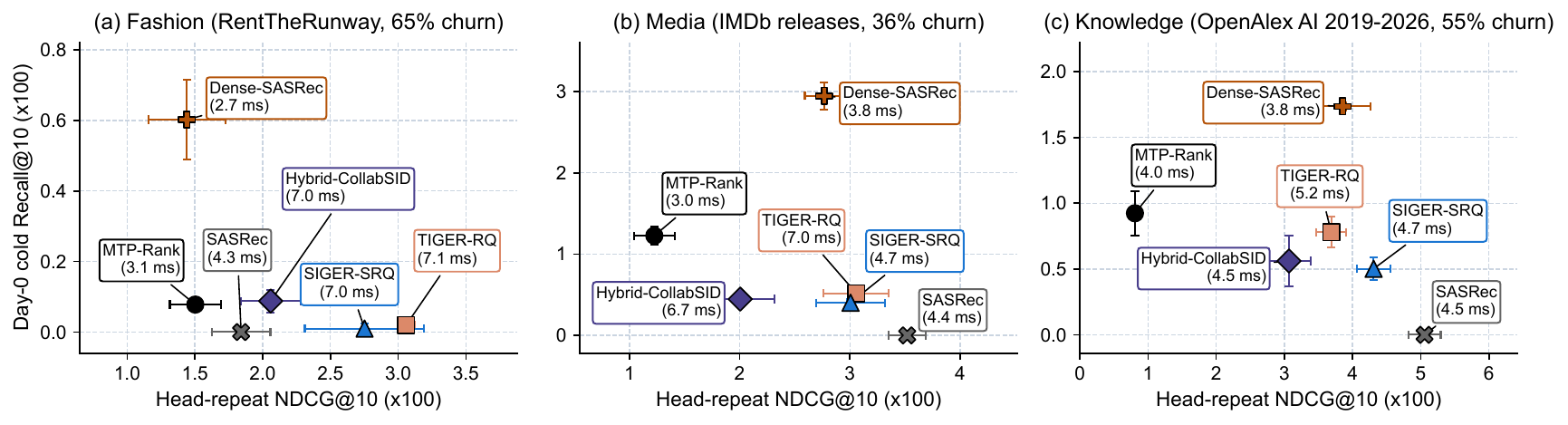}
  \caption{Three-seed head-repeat memorization (Normalized Discounted Cumulative Gain, NDCG@10 $\times 100$) versus Day-0 cold-start generalization (Recall@10 $\times 100$) Pareto frontier across all six reference recommenders, annotated with warmed-up single-query P99 decode latency on Apple M2 Pro Metal Performance Shaders (\texttt{MPS}). Error bars indicate $\pm 1$ standard deviation across seeds.}
  \label{fig:pareto}
\end{figure*}

\begin{table*}[!b]
\tablestyle{5.4pt}{1.10}
\begin{tabular}{llrrrrrrr}
\toprule
domain & model & params & all N@10 & head N@10 & warm N@10 & Day-0 R@10 & Day-0 leaf & P99 (ms) \\
\midrule
\texttt{fashion} & SASRec & 513K & 0.15$\pm$0.02 & 1.84 & 0.00 & 0.00$\pm$0.00 & 0.00 & 4.34 \\
 & Dense-SASRec & 366K & \textbf{0.28$\pm$0.03} & 1.44 & \textbf{0.18} & \textbf{0.60$\pm$0.11} & 0.60 & \textbf{2.67} \\
 & TIGER-RQ & 287K & 0.22$\pm$0.01 & \textbf{3.06} & 0.01 & 0.02$\pm$0.02 & \textbf{23.06} & 7.09 \\
 & SIGER-SRQ & 287K & 0.20$\pm$0.02 & 2.75 & 0.01 & 0.01$\pm$0.01 & 22.47 & 7.00 \\
 & MTP-Rank & 286K & 0.19$\pm$0.01 & 1.50 & 0.05 & 0.08$\pm$0.01 & 11.04 & 3.12 \\
 & Hybrid-CollabSID & 287K & 0.27$\pm$0.02 & 2.06 & 0.05 & 0.09$\pm$0.03 & 4.63 & 7.04 \\
\midrule
\texttt{media} & SASRec & 396K & 0.63$\pm$0.02 & \textbf{3.52} & 0.00 & 0.00$\pm$0.00 & 0.00 & 4.45 \\
 & Dense-SASRec & 366K & \textbf{1.20$\pm$0.04} & 2.77 & \textbf{1.36} & \textbf{2.95$\pm$0.17} & \textbf{2.95} & 3.75 \\
 & TIGER-RQ & 280K & 0.57$\pm$0.01 & 3.06 & 0.12 & 0.52$\pm$0.06 & 1.09 & 7.00 \\
 & SIGER-SRQ & 280K & 0.50$\pm$0.05 & 3.01 & 0.14 & 0.40$\pm$0.04 & 0.94 & 4.73 \\
 & MTP-Rank & 280K & 0.61$\pm$0.04 & 1.23 & 0.46 & 1.23$\pm$0.11 & 1.80 & \textbf{2.98} \\
 & Hybrid-CollabSID & 280K & 0.61$\pm$0.01 & 2.00 & 0.28 & 0.45$\pm$0.10 & 1.87 & 6.70 \\
\midrule
\texttt{knowledge} & SASRec & 564K & 1.04$\pm$0.04 & \textbf{5.06} & 0.00 & 0.00$\pm$0.00 & 0.00 & 4.45 \\
 & Dense-SASRec & 366K & \textbf{1.18$\pm$0.06} & 3.86 & \textbf{0.43} & \textbf{1.74$\pm$0.03} & 1.74 & \textbf{3.78} \\
 & TIGER-RQ & 287K & 1.05$\pm$0.03 & 3.69 & 0.23 & 0.78$\pm$0.12 & 1.85 & 5.21 \\
 & SIGER-SRQ & 287K & 1.09$\pm$0.04 & 4.31 & 0.11 & 0.50$\pm$0.08 & 1.11 & 4.74 \\
 & MTP-Rank & 286K & 0.52$\pm$0.01 & 0.81 & 0.30 & 0.92$\pm$0.17 & 1.84 & 3.98 \\
 & Hybrid-CollabSID & 287K & 1.00$\pm$0.05 & 3.07 & 0.26 & 0.56$\pm$0.19 & \textbf{6.87} & 4.53 \\
\bottomrule
\end{tabular}
\caption{Stratified sequential recommendation metrics ($\times 100$, 3-seed mean $\pm$ std across 98,698 causal queries in $T_5$ to $T_{12}$) and warmed-up single-query P99 decode latency (ms) on Apple M2 Pro \texttt{MPS}. N@10 denotes NDCG@10; R@10 denotes Recall@10; Day-0 leaf denotes prefix-trie leaf hit rate at 10. Best value per domain in each metric column is bolded.}
\label{tab:recommenders}
\end{table*}

\section{Head Memorization, Cold Start, and Decode Latency}
To evaluate retrieval quality and serving cost without confounding backbone capacity, we train six matched 2-layer causal Transformers ($d_{\text{model}}=128$, 4 attention heads, sequence history 16, 3 seeds $\{42, 43, 44\}$) strictly on $T_1$ to $T_4$ prefixes ($\tau < t$) and evaluate across 98,698 causal test queries in $T_5$ to $T_{12}$ (24,000 stratified queries on \texttt{media} and full test splits on \texttt{fashion} and \texttt{knowledge}). We compare: (1) atomic-ID \texttt{SASRec}~\cite{kang2018sasrec}; (2) continuous semantic two-tower \texttt{Dense-\allowbreak SASRec}, scoring unit-normalized active catalog vectors $x_i$ via scaled cosine similarity; (3) \texttt{TIGER-RQ}, executing on-device GPU prefix-trie beam search ($B=16$) over \texttt{RQ-VAE} tuples; (4) parameter-matched \texttt{SIGER-SRQ} over \texttt{SRQ-VAE} tuples; (5) single-pass 3-head parallel Multi-Token Prediction (MTP; \texttt{MTP-Rank}) over \texttt{SRQ-VAE} tuples, combining marginal token cross-entropy with the joint listwise sampled-softmax ranking objective of Oh et al.~\cite{oh2026netflix}; and (6) \texttt{Hybrid-\allowbreak CollabSID}. Whenever multiple active items share a decoded leaf, items rank deterministically by strictly causal prior popularity ($\text{window} < w$).

Figure~\ref{fig:pareto} and Table~\ref{tab:recommenders} expose a sharp head-versus-cold crossover across architectures. Atomic-ID \texttt{SASRec} excels at memorizing pre-cutoff \texttt{head\_repeat} items ($3.52$ on \texttt{media} and $5.06$ on \texttt{knowledge}) at $396\text{K}$ to $564\text{K}$ parameters, yet scores identically zero on every post-cutoff \texttt{recent\_warm} and \texttt{day0\_cold} item. Continuous \texttt{Dense-SASRec} ($366\text{K}$ parameters) achieves the highest overall Normalized Discounted Cumulative Gain (NDCG@10) across all three domains and exceeds the best discrete Semantic-ID model on Day-0 Recall@10 by $1.9\times$ to $6.7\times$ ($0.60$ vs.\ $0.09$ on \texttt{fashion}, $2.95$ vs.\ $1.23$ on \texttt{media}, and $1.74$ vs.\ $0.92$ on \texttt{knowledge}).

Comparing Day-0 item recall against Day-0 leaf hit rate in Table~\ref{tab:recommenders} explains why discrete SIDs trail continuous dense retrieval on new arrivals. On \texttt{fashion}, \texttt{TIGER-RQ} and \texttt{SIGER-SRQ} route $23.06\%$ and $22.47\%$ of zero-shot Day-0 queries to the exact ground-truth leaf within the top-10 beams, yet achieve only $0.02\%$ and $0.01\%$ item-level Day-0 Recall@10 because colliding leaves contain popular pre-cutoff garments that dominate causal tie-breaking. Conversely, discrete prefix-conditioned decoding compresses head-item structure efficiently: at $280\text{K}$ to $287\text{K}$ parameters (22\% to 49\% smaller than dense and atomic-ID baselines), \texttt{TIGER-RQ} and \texttt{SIGER-SRQ} lift \texttt{head\_repeat} NDCG@10 on \texttt{fashion} to $3.06$ and $2.75$ ($2.1\times$ and $1.9\times$ over \texttt{Dense-SASRec} at $1.44$), and \texttt{SIGER-SRQ} reaches $4.31$ versus $3.86$ on \texttt{knowledge}.

\begin{figure*}[!t]
  \centering
  \includegraphics[width=0.98\textwidth]{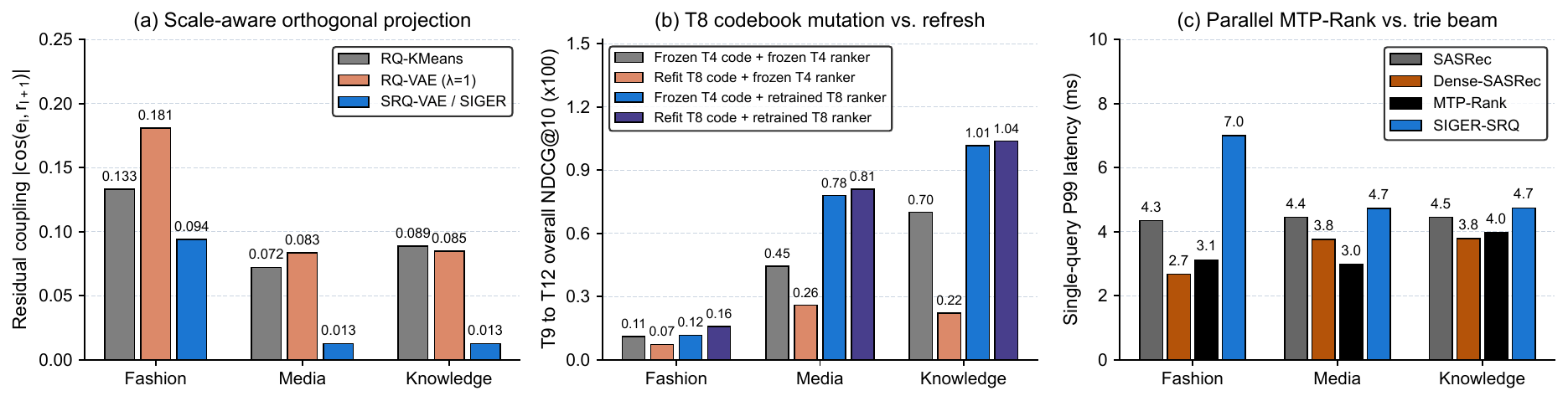}
  \caption{(a) Mean inter-level residual coupling $|\cos(e_l, r_{l+1})|$ across frozen $T_4$ tokenizers; (b) downstream $T_9$ to $T_{12}$ accuracy collapse when refitting a codebook at $T_8$ without retraining the sequential ranker versus weight-only and joint refresh on \texttt{SIGER-SRQ}; (c) warmed-up single-query P99 decode latency (ms) on Apple M2 Pro \texttt{MPS}.}
  \label{fig:diag}
\end{figure*}

On serving physics (Figure~\ref{fig:diag}(c) and Table~\ref{tab:recommenders}), replacing 3-step sequential GPU prefix-trie beam search with single-pass parallel \texttt{MTP-Rank} reduces warmed-up single-query P99 latency on Apple M2 Pro Metal Performance Shaders (\texttt{MPS}) from $7.00$ to $7.09$~ms down to $3.12$~ms on \texttt{fashion} ($2.24\times$ to $2.27\times$ speedup), from $4.73$ to $7.00$~ms down to $2.98$~ms on \texttt{media} ($1.59\times$ to $2.35\times$), and from $4.74$ to $5.21$~ms down to $3.98$~ms on \texttt{knowledge} ($1.19\times$ to $1.31\times$). Listwise ranking calibration also makes \texttt{MTP-Rank} the strongest pure-content discrete SID architecture on Day-0 cold recall across all three domains (and overall discrete leader on \texttt{media} at $1.23$ and \texttt{knowledge} at $0.92$), trading off joint prefix-conditioned head memorization when backbone capacity is small ($d_{\text{model}}=128$).

\section{Codebook Refits and Vocabulary Mutation}
A natural operational response to codebook collision drift is to refit the tokenizer periodically on accumulated catalog items. To test how mid-stream re-tokenization interacts with a deployed sequential model, we evaluate four lifecycle regimes at the midpoint $T_8$ across windows $T_9$ to $T_{12}$: keeping both $T_4$ codes and $T_4$ ranker frozen; feeding refit $T_8$ codes into the frozen $T_4$ ranker; retraining the ranker on $T_1$ to $T_8$ interactions while keeping the $T_4$ codebook frozen; and jointly refitting the $T_8$ codebook and retraining the $T_8$ ranker.

\begin{table*}[!t]
\tablestyle{4.9pt}{1.12}
\begin{tabular}{llrrrrrrrr}
\toprule
 & & \multicolumn{4}{c}{overall NDCG@10 ($T_9$ to $T_{12}$, $\times 100$)} & \multicolumn{4}{c}{overall Recall@10 ($T_9$ to $T_{12}$, $\times 100$)} \\
\cmidrule(lr){3-6} \cmidrule(lr){7-10}
domain & model & \shortstack{frozen $T_4$\\frozen $T_4$} & \shortstack{refit $T_8$\\frozen $T_4$} & \shortstack{frozen $T_4$\\retrain $T_8$} & \shortstack{refit $T_8$\\retrain $T_8$} & \shortstack{frozen $T_4$\\frozen $T_4$} & \shortstack{refit $T_8$\\frozen $T_4$} & \shortstack{frozen $T_4$\\retrain $T_8$} & \shortstack{refit $T_8$\\retrain $T_8$} \\
\midrule
\texttt{fashion} & SIGER-SRQ & 0.11 & 0.07 & 0.12 & \textbf{0.16} & 0.25 & 0.18 & 0.27 & \textbf{0.32} \\
 & Hybrid-CollabSID & 0.14 & 0.08 & 0.19 & \textbf{0.20} & 0.30 & 0.19 & 0.40 & \textbf{0.42} \\
\midrule
\texttt{media} & SIGER-SRQ & 0.45 & 0.26 & 0.78 & \textbf{0.81} & 0.96 & 0.57 & \textbf{1.52} & \textbf{1.52} \\
 & Hybrid-CollabSID & 0.47 & 0.42 & 0.75 & \textbf{0.96} & 1.00 & 0.92 & 1.47 & \textbf{2.18} \\
\midrule
\texttt{knowledge} & SIGER-SRQ & 0.70 & 0.22 & 1.01 & \textbf{1.04} & 1.36 & 0.49 & 1.89 & \textbf{1.96} \\
 & Hybrid-CollabSID & 0.77 & 0.06 & 0.78 & \textbf{0.88} & 1.37 & 0.13 & 1.35 & \textbf{1.67} \\
\bottomrule
\end{tabular}
\caption{Downstream $T_9$ to $T_{12}$ overall NDCG@10 and Recall@10 ($\times 100$) across four codebook / ranker lifecycle regimes (top line: codebook state; bottom line: ranker state). Refitting the codebook at $T_8$ without retraining the $T_4$ ranker triggers severe vocabulary-mutation loss, whereas retraining ranker weights over frozen $T_4$ \texttt{SRQ-VAE} codes recovers nearly all of a full joint re-index. Best result per row within each metric block is bolded.}
\label{tab:t8}
\end{table*}

Table~\ref{tab:t8} and Figure~\ref{fig:diag}(b) quantify the vocabulary-mutation trap. Unsupervised residual-quantization refits at $T_8$ rotate and permute cluster centroids, mutating over 99\% of historical 3-level item tuples and degrading a frozen $T_4$ ranker's NDCG@10 by 34\% to 68\% on \texttt{SIGER-SRQ} and 12\% to 92\% on \texttt{Hybrid-CollabSID} ($0.70 \to 0.22$ and $0.77 \to 0.06$ on \texttt{knowledge}). Retraining ranker weights at $T_8$ over a frozen \texttt{SRQ-VAE} codebook captures 96\% to 97\% of the accuracy of a full joint re-index on \texttt{media} ($0.78$ versus $0.81$) and \texttt{knowledge} ($1.01$ versus $1.04$) with zero catalog re-indexing. By contrast, \texttt{Hybrid-CollabSID} gains an additional 13\% to 28\% from a full joint $T_8$ codebook and ranker refresh ($0.75 \to 0.96$ on \texttt{media} and $0.78 \to 0.88$ on \texttt{knowledge}), where fresh interaction data replaces noisy linear collaborative imputations.

\section{Related Work}
\paragraph{Discrete semantic indexing and generative recommendation.} Differentiable Search Index (DSI)~\cite{tay2022dsi} and TIGER~\cite{rajput2023tiger} formulated retrieval as autoregressive decoding over hierarchical discrete identifiers derived from VQ-VAE~\cite{oord2017vqvae} and RQ-VAE~\cite{lee2022rqvae}. Subsequent industrial studies showed that Semantic IDs improve ranking generalization over random hashing at YouTube scale~\cite{singh2024better}, compared prefix beam search against listwise-calibrated parallel MTP on billion-parameter backbones at Netflix~\cite{oh2026netflix}, accelerated wide-beam trie decoding via row-tiled GPU kernels~\cite{yang2026recogem}, and reduced inter-level residual correlation via scale-aware projection~\cite{xiao2027siger}. \bench unifies these tokenization, decoding, and serving axes under longitudinal catalog churn.

\paragraph{Temporal data leakage in recommender evaluation.} Ji et al.~\cite{ji2023leakage} demonstrated that random and leave-last-one-out splits without global timestamp cutoffs leak future item popularity into offline training. \bench extends strict point-in-time causality from interaction splitting to feature curation, embedding standardization, and Semantic-ID codebook fitting~\cite{misra2021sculpting}.

\section{Limitations and Ethical Scope}
\bench pairs moderate catalog sizes ($1.6\text{K}$ to $5.5\text{K}$ items per domain) with proportional codebooks $K \in \{16, 24\}$ ($N / K^3 \approx 0.39$) so researchers can run multi-seed lifecycle sweeps on a single workstation GPU. At billion-parameter LLM scale with deeper codebooks ($K \ge 256$), prefix-conditioned beam search narrows or reverses the overall quality gap relative to factorized MTP~\cite{oh2026netflix}. Quarterly OpenAlex sampling ranks works by cumulative citations, introducing citation survivorship bias in early windows, and upstream IMDb metadata carries academic non-commercial research terms. All user identifiers are pseudonymized keys with zero personally identifiable data.

\section{Conclusion and Discussion}
\bench establishes a zero-leakage longitudinal testbed for generative recommendation under realistic catalog turnover. For practitioners designing production stacks, our experiments suggest three concrete guidelines: (1) use scale-aware orthogonal quantization (\texttt{SRQ-VAE}) when freezing pure-content codebooks across quarters so frequent ranker weight refreshes can avoid costly catalog re-indexing; (2) pair discrete Semantic-ID generators with a continuous dense retrieval path or hybrid intra-leaf ranker whenever Day-0 cold-start inventory is business-important, rather than relying on popularity tie-breaking inside colliding leaves; and (3) reserve collaborative Semantic-ID levels for pipelines equipped to run synchronized codebook and ranker re-indexes or Procrustes-aligned centroid continuation. Code, Parquet splits, precomputed \texttt{FP16} embeddings, and Croissant 1.0 metadata are released at \href{https://github.com/rishabhmisra/DriftSID-Bench}{\texttt{github.com/\allowbreak rishabhmisra/\allowbreak DriftSID-Bench}}.

\paragraph{Acknowledgments.} We thank arXiv for access to its open-access interoperability infrastructure and OpenAlex for maintaining an open CC0 scholarly graph.

\FloatBarrier

\end{document}